\documentclass[11pt,nofootinbib,floatfix]{revtex4-2}

\usepackage{TeXplatesPhysics}

\makeatletter
\renewcommand*\l@section{\@dottedtocline{1}{0em}{2.2em}}
\renewcommand*\l@subsection{\@dottedtocline{2}{2.4em}{2.6em}}
\makeatother

\newcommand{\rH}{{\ensuremath{r_\text{H}}}}
\newcommand{\rc}{{\ensuremath{r_\text{c}}}}
\newcommand{\zH}{{\ensuremath{z_\text{H}}}}
\newcommand{\zc}{{\ensuremath{z_\text{c}}}}
\newcommand{\zN}{{\ensuremath{z_\text{N}}}}

\usepackage{mathrsfs}
\usepackage{graphicx}
\usepackage{amsmath}
\usepackage{amsfonts}
\usepackage{amssymb}
\usepackage{color}

\usepackage{epsfig}
\usepackage{eepic}
\usepackage{bbm}
\usepackage{dcolumn}
\usepackage{bm}
\usepackage{ulem}
\usepackage{diagbox}
\usepackage{multirow}

\renewcommand{\selectlanguage}[1]{}

\newcommand{\omits}[1]{}

\def\bc{\begin{center}}

\def\ec{\end{center}}
\def\be{\begin{eqnarray}}
\def\ee{\end{eqnarray}}

\definecolor{dyellow}{rgb}{1.,0.8,.0}
\definecolor{myblue}{rgb}{.1,.1,.7}
\definecolor{dcyan}{rgb}{.0,.6,.6}
\definecolor{cyan}{rgb}{0.4,1.0,1.0}
\definecolor{dmagenta}{rgb}{0.6,0.0,0.6}
\definecolor{brown}{rgb}{0.6,0.2,0.}
\definecolor{darkblue}{rgb}{.0,.0,0.5}
\definecolor{darkred}{rgb}{0.75,0.0,0.0}
\definecolor{orange}{rgb}{1.,.6,.0}
\definecolor{dorange}{rgb}{0.8,.4,.0}
\definecolor{green}{rgb}{0.0,1.0,0.0}
\definecolor{darkgreen}{rgb}{0.0,0.6,0.0}
\definecolor{purple}{rgb}{.4,.0,.4}
\definecolor{lightgrey}{rgb}{0.7, 0.7, 0.7}
\definecolor{grey}{rgb}{0.4, 0.4, 0.4}

\def\be{\begin{equation}}
\def\ee{\end{equation}}
\def\bea{\begin{eqnarray}}
\def\eea{\end{eqnarray}}

\def\>{\rangle} 
\def\<{\langle} 

\begin{document}

\title{Thermodynamic topology of two horizons in a quantum de Sitter black hole}

\author{Haoxin Mo\textsuperscript{1}} \email{mohx7@mail2.sysu.edu.cn}
\author{Jia-Rui Sun\textsuperscript{1}} \email{sunjiarui@sysu.edu.cn}

\affiliation{\textsuperscript{1}School of Physics and Astronomy, Sun Yat-sen University, Guangzhou 510275, China}

\begin{abstract}
    The quantum de Sitter (dS) black hole is a three-dimensional braneworld black hole embedded in an asymptotically four-dimensional anti-de Sitter (AdS) spacetime, which incorporates quantum corrections via the braneworld mechanism. We apply the thermodynamic topology approach to this kind of black hole and show that,
    when the black hole horizon and the cosmological horizon are considered as two separate thermodynamic systems,
    the topological numbers are both found to be $W = -1$,
    indicating local thermodynamic instability.
    When the two horizons are considered as a whole
    effective thermodynamic system, by considering
    three different effective entropies, 
    namely, the sum and difference of the entropies at the two horizons,
    as well as the R\'enyi effective entropy, which introduces non-extensivity, it is shown that
    the sum and R\'enyi effective entropies always yield $W = +1$,
    while the difference effective entropy exhibits two defects with $W = -1$
    and $W = +1$ that merge into a single $W = 0$ defect at the minimal
    effective temperature.
    Moreover, we also investigate the effect of quantum corrections on the thermodynamic topology by comparing the quantum dS black hole with the classical dS black hole in new massive gravity and show that 
    the topological numbers of the latter are $W = +1$ at both horizons,
    which indicates that quantum corrections can modify the thermodynamic 
    topological class.
\end{abstract}

\maketitle
\newpage
\section{Introduction}

A remarkable feature of black holes is that they can be treated as a thermodynamic system, not only as a classical analogy%
~\cite{bardeenFourLawsBlack1973},
but also as a result of quantum effects in the gravitational field at the horizon, 
as revealed by the seminal works of Bekenstein%
~\cite{Bekenstein:1973ur} and Hawking%
~\cite{hawkingParticleCreationBlack1975,hawkingBlackHolesThermodynamics1976}
that the black hole possesses entropy $S_\text{BH}$ proportional to its horizon area, 
and actually emits thermal radiation with temperature proportional to the surface
gravity at the horizon
\begin{equation}
    S_\text{BH} = \frac{\text{Area}}{4 G_\text N}, 
    \qquad
    T = \frac{ \kappa}{2\pi}.
\end{equation}
Moreover, it was shown that Einstein's equation can be derived from the first law of thermodynamics by assuming the proportionality of entropy to the horizon area, 
which reveals a deep connection between gravity and thermodynamics~\cite{Jacobson:1995ab}. 
So far, much progress has been made in the study of black hole thermodynamics, 
such as the proposal of black hole thermodynamics in extended phase space for AdS and dS black holes in which the cosmological constant acts as the pressure~\cite{Kubiznak:2012wp,Kubiznak:2016qmn,Cai:2013qga}, 
and the covariant derivation of thermodynamic volume in this formalism~\cite{Xiao:2023lap}, 
the holographic interpretation of Hawking-Page phase transition as the confinement/deconfinement phase transition of strongly coupled quantum fields in the AdS/CFT correspondence~\cite{Witten:1998zw}, 
as well as the island formula proposed to calculate the entanglement entropy of Hawking radiation~\cite{Almheiri:2019hni}, etc.

Recently, a new approach suggested that black hole solutions can be characterised by 
topological defects in the thermodynamic parameter space~\cite{Wei:2021vdx,Wei:2022dzw} by
utilizing Duan's $\phi$-mapping topological current theory~\cite{Duan:1999tw}.
To construct the topological current, one defines a generalised free energy
$\mathcal F = E - S/\tau$, which can be viewed as an off-shell extension of the
usual free energy forced to equilibrate with a cavity at temperature $\tau^{-1}$.
When the system is at an actual on-shell solution, the generalized free energy
is extremized with respect to the horizon radius $r_\text H$, so that
\begin{equation}
    \pdiff{\mathcal F} {r_\text H} = 0,
    \quad
    \tau = \frac 1 {T}.
\end{equation}
The $\phi$-vector field and the corresponding winding number at
$(r_{\text H,0}, \varTheta_0)$ are hence constructed as
\begin{equation}\label{eq: phi and W}
    \phi(r_\text H, \varTheta) = \begin{pmatrix}
        \pdiff{\mathcal F} {r_\text H} \\
        - \cot \varTheta \csc \varTheta
    \end{pmatrix},
    \quad
    W(r_{\text H,0}, \varTheta_0) 
        = \frac 1 {2\pi}\oint\limits_{C^+(r_{\text H,0}, \varTheta_0)}  \dif \varOmega,
\end{equation}
where $C^+(r_{\text H,0}, \varTheta_0)$ is a counter-clockwise contour enclosing the point $(r_{\text H,0}, \varTheta_0)$,
and $\dif \varOmega$ is the angle differential of the normalised vector $\vec n = \vec \phi / \| \vec \phi \|$.

The topological numbers are non-zero only when the point $(r_{\text H,0}, \varTheta_0)$ is a topological defect, that is, 
when $\phi(r_{\text H,0}, \varTheta_0) = 0$,
which is equivalent to the on-shell condition $\partial \mathcal F / \partial r_\text H = 0$,
and the auxiliary parameter $\varTheta = \pi / 2$.
It is shown that the topological numbers can characterize the thermodynamic stability of black holes and classify them into different classes~\cite{Wei:2021vdx}. Later on, the approach of thermodynamic topology has been applied to various kinds of black holes to study their thermodynamic properties from the topological point of view, such as the rotating black hole%
~\cite{wuTopologicalClassesThermodynamics2023}, charged AdS black holes%
~\cite{Wei:2021vdx,Li:2023men}, and 
the quantum BTZ black hole~\cite{Wu:2024txe}.
It has also been generalized to the universal classification~\cite{Wei:2024gfz, wuNovelTopologicalClasses2025} and to the R\'{e}nyi statistics~\cite{Tong:2023kob}, see~\cite{Wei:2026upy,Wang:2023qxw,Xia:2026nsp} for more related studies.

In addition to the black hole horizon, the cosmological horizon also exhibits thermodynamic behaviour, as in asymptotically dS spacetimes~\cite{gibbonsCosmologicalEventHorizons1977}. Nevertheless, the thermodynamic topology of dS horizons has rarely been investigated, especially for dS black holes containing both a black hole horizon and a cosmological horizon.
A typical feature of the dS black hole is that its two horizons usually have different Hawking temperatures, 
which indicates that the whole system is in a non-equilibrium state. 
Although many attempts have been made to understand the thermodynamic properties of the dS black hole, 
e.g., 
to respectively treat each horizon as an independent thermodynamic system%
~\cite{Gomberoff:2003ea,Shankaranarayanan:2003ya}, or try to deal with the two horizons as a whole system by introducing the effective temperature and entropy~\cite{pappasSchwarzschildSitterSpacetime2017}, 
there has been no agreement on how the total thermodynamic properties incorporating
both horizons should be treated. 

\omits{The dS BHs are of particular interest since our universe is observed to be
experiencing an accelerated expansion, while $\Lambda$CDM model, the standard
model that suggests the accelerated expansion is driven by a positive cosmological
constant, or dark energy, is consistent with all the current observations\cite{perlmutterMeasurements42HighRedshift1999,riessObservationalEvidenceSupernovae1998}.
Hence, an asymptotically dS model might be a better candidate for the realistic cosmology,
studying which might shed some light on the understanding of our universe.}

The approach of thermodynamic topology provides a new way to investigate the thermodynamics of dS black holes. 
On the other hand, 
the thermodynamic-topology method has been mostly utilized to study the classical black holes. 
An interesting question is whether quantum corrections can affect the topological number of black holes. 
To verify it, 
in the present paper, 
we will investigate the thermodynamic topology of a quantum dS black hole, 
namely, a three-dimensional braneworld dS black hole embedded in a bulk AdS$_4$ spacetime, 
which is an AdS C-metric describing an accelerating black hole in the bulk~\cite{emparanBlackHolesDS$_3$2022}. 
According to the braneworld mechanism, 
there exist both gravity and quantum fields on the brane, 
so the thermodynamics of the dS braneworld black hole contains quantum effects from quantum fields~\cite{Emparan:2002px}, 
which is different from the usual AdS/CFT correspondence in which the boundary theory is a CFT without gravity~\cite{maldacenaLargeNLimitSuperconformal1999,wittenSitterSpaceHolography1998,duffTASILecturesBranes1999}. 

To compare the thermodynamic topology of the quantum dS black hole with that of its classical counterpart, we consider the dS black hole in the new massive gravity
(NMG)~\cite{bergshoeffMassiveGravityThree2009}. The 
NMG is a three-dimensional higher-derivative gravity theory whose action
consists of the Einstein--Hilbert term supplemented by a specific quadratic
curvature combination and admits a Schwarzschild-like dS black hole solution
with two horizons~\cite{Kwon:2013ffa}.
From the braneworld perspective, the action of the NMG arises as the leading
higher-derivative correction to the effective action of the brane reduced from the bulk
AdS gravity~\cite{emparanBlackHolesDS$_3$2022}, making it a natural classical
counterpart to the quantum dS black hole, namely, they are both three-dimensional dS black holes with two
horizons, but the quantum dS black hole encodes quantum corrections to all orders whereas the
black hole from the NMG retains only the leading term.
It is shown that the thermodynamic-topology analysis of the NMG dS black hole therefore provides a
classical baseline against which the quantum effects on the topological
classification can be assessed. The results indicate that quantum corrections can modify the thermodynamic topological class of black holes.

The structure of the paper is as follows:
In Section~\ref{section: qdS BH}, we review the quantum dS black hole solution
and its thermodynamic properties at the two horizons, 
and show that it is thermodynamically unstable at both horizons, 
as indicated by the heat capacity.
In Section~\ref{section: thermo topology}, we apply the topological current theory to
the two horizons separately, and compare with the result obtained from the heat capacity.
Three effective entropies and temperatures prescriptions to integrate the two
horizons into an effective thermodynamic system and the analysis on the thermodynamic
topology and stability are given in Section~\ref{section: effective system}.
In Section~\ref{section: NMG}, the dS black hole in NMG is introduced as a
classical comparison, and the same thermodynamic topology analysis is carried out;
the contrast with the results of the quantum dS black hole is discussed.
The summary of the results is given in Section~\ref{section: conclusion}.

\section{Quantum dS black hole and its thermodynamics at two horizons}%
\label{section: qdS BH}
\subsection{Accelerating AdS C-metric and quantum dS black hole}
The three-dimensional quantum dS black hole is a braneworld black hole
where the bulk spacetime is an AdS C-metric with dS slice of radius $R_3$~\cite{plebanskiRotatingChargedUniformly1976, emparanExactDescriptionBlack2000}
\begin{equation}
    ds^2_\text{bulk} = \frac{\ell}{(\ell + xr)^2} \left[
        - H(r) \dif t^2 + \frac{\dif r^2}{H(r)} + r^2 \left(
            \frac{\dif x^2}{G(x)} + G(x) \dif \phi^2
         \right)
     \right],
\end{equation}
where
\begin{equation}\label{eq: H and G}
    H(r) = 1 - \frac{r^2}{R^2_3} - \frac{\mu \ell} r,
    \quad
    G(x) = 1 - x^2 - \mu x^3,
\end{equation}
as an exact solution to Einstein's field equation with negative cosmological
constant $\varLambda = - 3/\ell_4^2$.
The parameter $\mu > 0$ is the mass parameter of the four-dimensional black hole,
and $\ell > 0$ is related to the brane tension via $\ell^{-1} = 2\pi G_4 \tau$,
and is related to the dS radius $R_3$ via $\ell^{-2} = R_3^{-2} + \ell_4^{-2}$.

In the bulk spacetime, there is a horizon at the zero point $x = x_1$ of $G(x)$,
where $0 < x_1 \le 1$. 
The dS brane we are interested in is located at the slice $x = 0$%
~\cite{emparanBlackHolesDS$_3$2022},
separating the bulk into two copies of the $x > 0$ part, 
and the induced metric on the brane is
\begin{equation}
    ds^2 
        = - f(\bar r) \dif \bar t^2 
        + \frac{\dif \bar r^2}{f(\bar r)} 
        + \bar r^2 \dif \bar \phi^2,
    \quad
    f(\bar r) 
        = 1 - 8 \mathcal G_3 M 
        - \frac{\ell F(M)}{\bar r} 
        - \frac{\bar r^2}{R_3^2},
\end{equation}
where the coordinate rescaling $t = \eta \bar t$, $r = \bar r / \eta$, 
$\phi = \eta \bar \phi$ ($\eta = 2 x_1 / (3 - x_1^2)$) is taken so that
$\bar \phi$ does have the standard $2\pi$ periodicity. Hence, in the rescaled 
coordinates the mass parameter $M$ and a mass function $F(M)$ can be read off:
\begin{equation}\label{eq: M and F(M)}
    8 \mathcal G_3 M = 1 - \eta^2 = 1 - \frac{4x_1^2}{(3 - x_1^2)^2},
    \quad
    F(M) = \frac{8(1 - x_1^2)}{(3 - x_1^2)^3},
\end{equation}
where $\mathcal G_3$ is the renormalised three-dimensional Newton's constant~\cite{emparanQuantumBTZBlack2020}. 
The term $\ell F(M) / \bar r$ represents the quantum backreaction effect, hence
the solution on the \dS[3] slice can be called a quantum dS black hole. 

Unlike the classical \dS[3] black hole,
an interesting feature of the quantum dS black hole is that there are two horizons, 
i.e., 
the positive solutions to $f(\bar r) = 0$ or $H(r) = 0$:
the black hole horizon at $\bar r = r_\text{H} / \eta$
and the cosmological horizon at $\bar r = r_\text{c} / \eta$,
which is similar to classical \dS{} black holes in higher dimensions.

Using the same notation of Ref.~\cite{emparanQuantumBTZBlack2020, emparanBlackHolesDS$_3$2022}, we denote
\begin{equation}
    z_i = \frac{R_3}{r_i},
    \quad
    \nu := \frac {\ell}{ R_3},
\end{equation}
where $i = \text{H}, \text{c}$ labels the black hole horizon and the cosmological
horizon respectively.
The dimensionless parameter $\nu > 0$ represents the strength of the quantum
backreaction effect, 
and since $0 \leq \rH \leq \rc \leq R_3$ and $0 < x_1 \leq 1$, 
the range for $z_i$s is $\zH \geq z_\text N \geq \zc \geq 1$.
In such parameterisation~\cite{emparanQuantumBTZBlack2020}:
\begin{equation}\label{eq: x_1}
    x_1^2 = \frac 1 {\zH^2} \frac{1 + \nu \zH^3}{1 + \nu \zH}
            = \frac 1 {\zc^2} \frac{1 + \nu \zc^3}{1 + \nu \zc},
\end{equation}
\begin{equation}\label{eq: r_i}
    r_i^2 = R_3^2 \frac{1 + \nu z_i}{1 + \nu z_i^3}.
\end{equation}
\begin{equation}\label{eq: reparam G_3}
    \mathcal G_3 = \frac{\ell_4}{\ell} G_3 = \frac{G_3}{\sqrt{1 - \nu^2}}.
\end{equation}
Note that $\zH$ and $\zc$ are not independent, as
they are the two solutions to the same equation Eq.~\eqref{eq: x_1}.

\subsection{Thermodynamics at two horizons}

The mass of the quantum dS black hole, the temperatures and the entropies at the two horizons can be expressed as
\begin{equation}\label{eq: M}
    M = \frac{1}{8 \mathcal G_3}
    \frac{(z^2 - 1)(9z^2 - 1 + 8\nu z^3)}{(3z^2 - 1 + 2\nu z^3)^2},
\end{equation}
\begin{equation}\label{eq: temperature}
    T_i = \frac{z_i}{2\pi R_3} \frac{|2 + 3\nu z_i - \nu z^3_i|}{
        3z_i^2 - 1 + 2\nu z_i^3
    },
\end{equation}
\begin{equation}\label{eq: entropy}
    S_{\text{gen}, i}^{(3)}
    = S_\text{BH}^{(4)}(r_i) = \frac{\text{Area}(r_i)}{4G_4}
    = \frac{\pi R_3}{\mathcal G_3}
    \frac{z_i}{3z_i^2 - 1 + 2\nu z_i^3},
\end{equation}
where the generalised entropy $S_\text{gen}$ on the \dS[3] brane at $r_i$ is
given via the holographic dictionary by the geometric area of the bulk horizon
at $r_i$, 
which can be interpreted as the expression of holographic entanglement entropy in the braneworld mechanism~\cite{Ryu:2006bv,Emparan:2006ni}. 
The absence of the subscript ${}_\text H$ or ${}_\text c$ in the 
expression of $M$ is because $\zc$ and $\zH$ are not independent;
both $\zc$ and $\zH$ give the same value of $M$. When $x_1$ gets too small, 
the two horizons coincide at the Nariai limit $r_\text{N} = R_3 / \sqrt 3$,
or in the $(z, \nu)$-parameterisation,
\begin{equation}\label{eq: Nariai limit}
    \zH = \zc = z_\text{N} = 
    \left(
        \sqrt{1/\nu^2 - 1} + \frac 1 \nu
    \right)^{1/3}
    + \left(
        \sqrt{1/\nu^2 - 1} + \frac 1 \nu
    \right)^{-1/3}.
\end{equation}

If the black hole and cosmological horizons are regarded as independent systems, 
their first laws of thermodynamics can be written respectively as
\begin{equation}\label{eq: first law}
    \dif M = T_\text{H} \dif S_{\text{gen}, \text{H}}^{(3)},
    \quad
    \dif M = - T_\text{c} \dif S_{\text{gen}, \text{c}}^{(3)}.
\end{equation}
The heat capacities can be calculated by differentiating the ``internal energy''
(mass) with respect to the temperature at each horizon:
\begin{equation}\label{eq: heat capacity}
    C_i = \left(
        \pdiff M T
    \right)_i
        = \frac{\partial_{z_i} M}{\partial_{z_i} T_i}
        = - \frac{\pi}{2\mathcal G_3}
        \frac{
            (4\nu z^3_i + 3z^2_i + 1)
            z_i |\nu z_i^3 - 3 \nu z_i - 2|}{
             (2\nu z_i^3 + 3z_i^2 - 1)(
                \nu z_i^3 + 3\nu z_i^2 + 1
             )(\nu z_i^3 + 1)
            },
\end{equation}
which is always negative at both horizons, 
and the difference in monotonicities is due to the opposite signs in the first
law at the two horizons.
The negativity of the heat capacities indicates thermodynamic instability of the
quantum dS black hole at both horizons, which will be revisited in the thermodynamic-topology
analysis in the following section.

\section{Thermodynamic topology of the two horizons}%
\label{section: thermo topology}

To apply the approach of thermodynamic topology, the generalised free energy,
traditionally defined as $\mathcal F = M  - S / \tau$%
~\cite{Wei:2021vdx,Wei:2022dzw}, 
needs to be extremized with respect to the horizon radius $r_\text H$ or $r_\text c$, 
which is equivalent to the on-shell condition $\partial \mathcal F / \partial z = 0$
and $\tau = 1/T_i$ at each horizon.

In the case of the quantum dS black hole, 
since the first law at the cosmological horizon, Eq.~\eqref{eq: first law}, 
has a negative sign, 
we need to define the generalised free energy separately:
\begin{equation}
    \mathcal F_\text{H} = M - \frac{S_{\text{gen}, \text{H}}^{(3)}}{\tau_\text{H}},
    \quad
    \mathcal F_\text{c} = M + \frac{S_{\text{gen}, \text{c}}^{(3)}}{\tau_\text{c}}.
\end{equation}

Afterwards, we can apply the topological current theory to the two horizons
separately, using Eq.~\eqref{eq: phi and W}:
\begin{equation}
    \vec \phi_i(z, \varTheta) = \begin{pmatrix}
        \pdiff{\mathcal F_i} z \\
        - \cot \varTheta \csc \varTheta
    \end{pmatrix},
    \quad
    W_i(z_0, \varTheta_0) 
        = \frac 1 {2\pi}\oint\limits_{C^+(z_0, \varTheta_0)}  \dif \varOmega_i,
\end{equation}
where $i = \text H, \text c$, 
$C^+(z_0, \varTheta_0)$ is a counter-clockwise contour enclosing the point
$(z_0, \varTheta_0)$, 
and $\dif \varOmega_i$ is the angle differential of the normalised vector
$\vec n_i = \vec \phi_i / \| \vec \phi_i \|$.

The topological number $W_i(z_0, \varTheta_0)$ is non-zero only when the point
$(z_0, \varTheta_0)$ is a topological defect, that is, 
when $\vec \phi_i(z_0, \varTheta_0) = 0$, 
which is equivalent to the on-shell condition $\partial \mathcal F_i / \partial z = 0$,
and the auxiliary parameter $\varTheta = \pi / 2$.\footnote{
Since $\dif z / \dif r = - R_3 / r^2$, 
we have an extra negative sign in the first component of the topological current, 
which does not affect the position of the zeros and the topological number,
because the direction of the contour is also reversed.}

\begin{figure}
    \centering
    \includegraphics[width=0.8\textwidth]{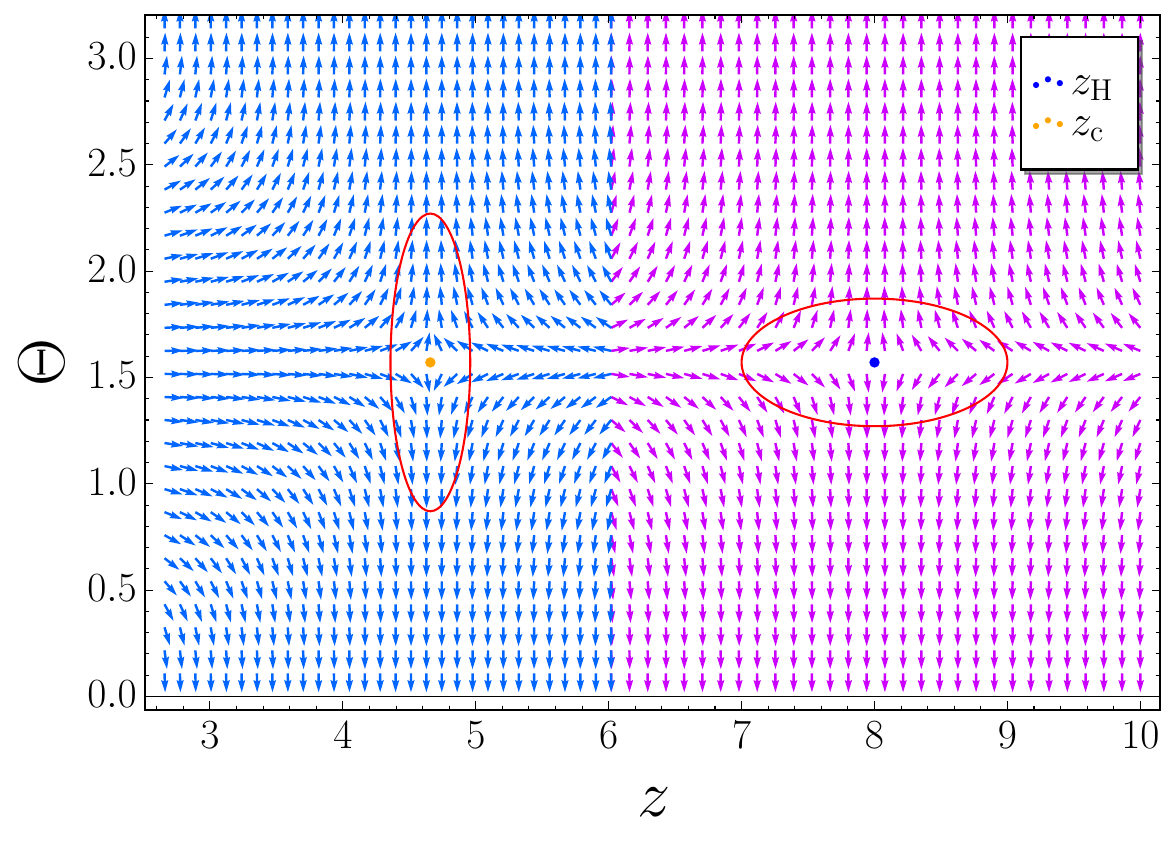}
    \caption{
        The distribution of the $\vec{n}_\text H$ and $\vec{n}_\text c$ vector fields 
        in the $(z, \varTheta)$ plane, $\nu = 0.01$, $R_3 = 1$, 
        where the two defects and their corresponding contours $C^+$ are also 
        shown.
        The two vector fields are separated by the line $z = z_\text N$,
        the Nariai limit.
    }
\end{figure}

By numerically scanning through a wide range of the parameter space $(\nu, \zH)$ 
($\nu \in [0.01, 1]$, $\zH \in (z_\text N, 1000]$),
we find that the topological numbers at both horizons are $W=-1$.
As per the proposal of Ref.~\cite{Wei:2021vdx}, such a topological number
indicates that the quantum dS black hole is thermodynamically unstable at both horizons,
which is consistent with the negativity of the heat capacities at both horizons. The thermodynamic instability suggests that, if the two horizons are regarded
as two independent thermodynamic systems with no interaction,
the solution is actually maximizing the free energy, rather than minimizing the
free energy; hence if the system is perturbed, it will deviate from the solution
and never reach an equilibrium.
The topological nature of the winding number suggests that such instability is
robust against continuous deformation of the system.

However, what we have obtained here is called a ``local'' thermodynamic
instability, since we treat the two horizons as two separate thermodynamic systems.
The total thermodynamic properties of the quantum dS black hole require the consideration of a total
effective thermodynamic system by including the interaction between the two horizons.

\section{Effective thermodynamic systems and their thermodynamic topology}%
\label{section: effective system}

Since the two horizons of the quantum dS black hole have different temperatures, the whole system is in a non-equilibrium state. 
Several different ways have been used to investigate the total thermodynamic properties of the dS-like black holes, e.g., some works adopted the simple sum of the two-horizon entropies
$S_\text{sum} = S_\text H + S_\text c$, which is supported by analyses using Iyer--Wald formalism,
where the total entropy of the effective system is understood as the Noether charge corresponding to the Killing vector at the horizons%
~\cite{uranoMechanicalFirstLaw2009}. 
Due to a lacking of the consideration of the interactions between the two horizons, 
it should only be applicable when the two horizons are far away from each other.
Some other works used the difference of the two-horizon entropies
$S_\text{diff} = S_\text c - S_\text H$,
in which the entropy of the radiation region outside the black hole horizon and inside the cosmological horizon is considered~\cite{kantiEffectiveTemperaturesRadiation2017}. Ref.~\cite{chunaksornThermodynamicsAsymptoticallySitter2022} argued that since the entropy is proportional to the area, simple summation shall not work
when combining two systems. 
Instead, they should be considered as Tsallis entropies $S_\text T = S_\text{BH}$, and the R\'enyi entropy
\begin{equation}
    S_\text{R} = \frac {\ln (1 + \lambda S_\text T)} \lambda
\end{equation}
is the one that is additive, where $\lambda$ is a non-extensive parameter, representing the interaction between the two horizons, which has a range $0 < \lambda < 1$. 
In such a prescription, the effective entropy is the sum of the two
R\'enyi entropies:
\begin{equation}
    S_\text R = S_\text{R, H} + S_\text{R, c} = \frac 1 \lambda \ln \left[
        (1 + \lambda S_\text{H})(1 + \lambda S_\text{c})
    \right].
\end{equation}

\begin{figure}
    \centering
    \subcaptionbox{
        The effective entropies as functions of $\zH$.\label{fig: S-eff}
    }{\includegraphics[width=0.47\textwidth]{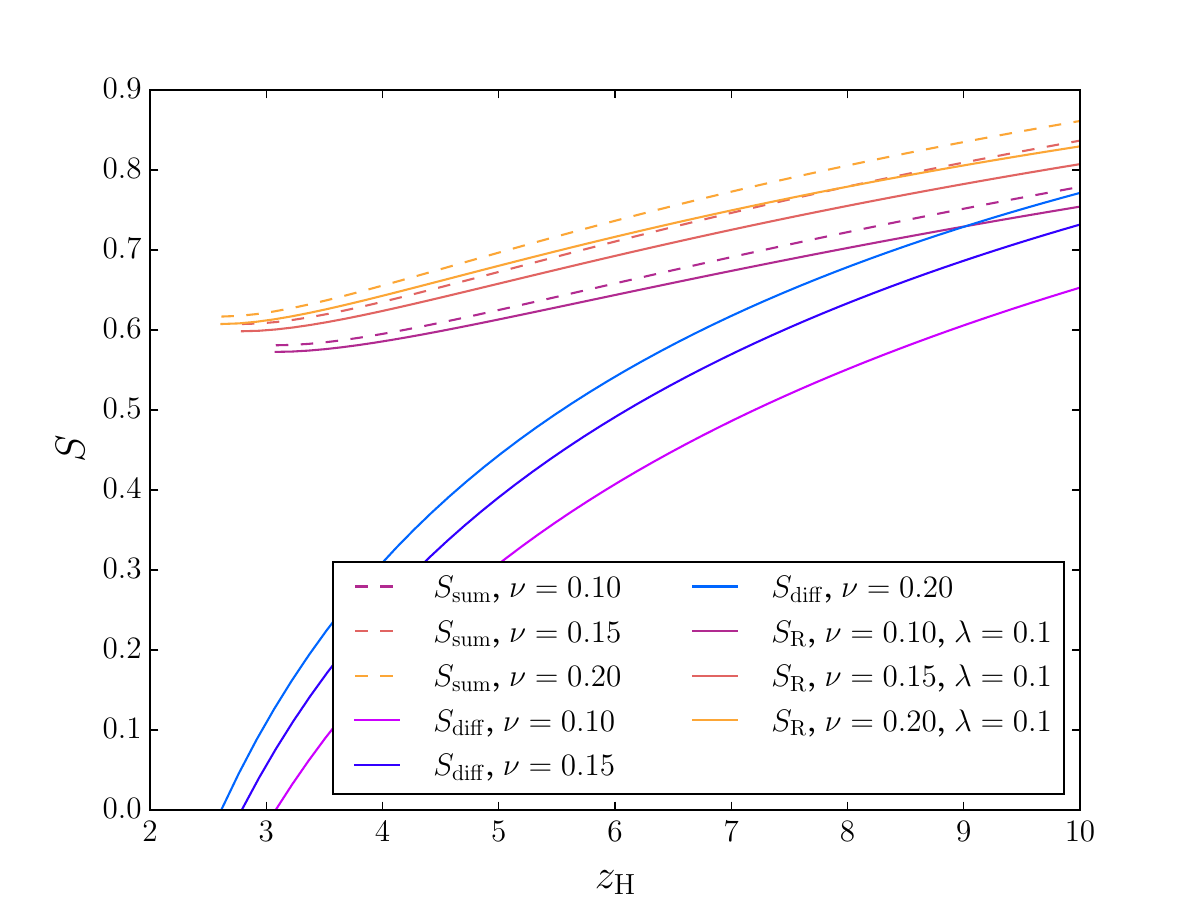}}
    \hspace{0.01\textwidth}
    \subcaptionbox{
        The effective temperatures as functions of $\zH$.\label{fig: T-eff}
    }{\includegraphics[width=0.47\textwidth]{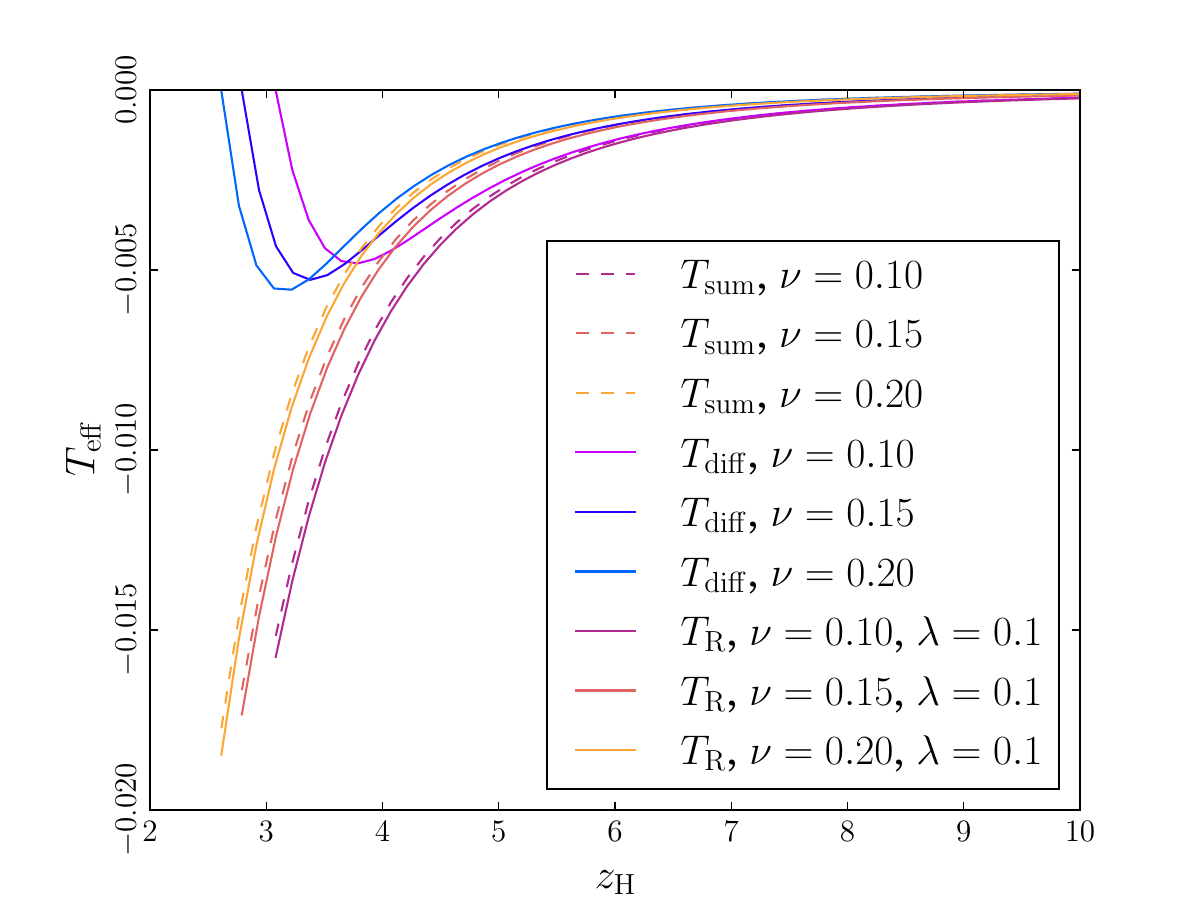}}
    \caption{
        The effective entropies and the effective temperatures as functions of $\zH$. In the plot, $R_3 = \mathcal G_3 = 1$.
    }
\end{figure}

Without further knowledge of the microscopic statistics,
we adopt $S_\text{sum}$, $S_\text{diff}$ and $S_\text R$ as the three effective entropies of the system and they are illustrated as the functions of $z_{\rm H}$ in Fig.~\ref{fig: S-eff}.

The effective temperature is defined by differentiating the mass with
respect to the effective entropy:
\begin{equation}\label{eq: T_eff}
    T_\text{eff} = \left(
        \pdiff M {S_\text{eff}}
    \right) = \frac{\partial_z M|_{z = \zH} \dif \zH}{
        \partial_\zH S_\text{eff} \dif \zH + \partial_\zc S_\text{eff} \dif \zc
    }
    = \frac{\partial_z M|_{z = \zH}}{
        \partial_\zH S_\text{eff} 
        + \partial_\zc S_\text{eff}\diff \zc\zH 
    }
\end{equation}
where the relation between the differentials $\dif \zH$ and $\dif \zc$ is given
by differentiating the relation Eq.~\eqref{eq: x_1}:
\begin{equation}
    \frac{\nu \zH^3 - 3 \nu \zH - 2}{(\nu \zH + 1)^2 \zH^3}\dif \zH
    = \frac{\nu \zc^3 - 3 \nu \zc - 2}{(\nu \zc + 1)^2 \zc^3}\dif \zc.
\end{equation}
When applying Eq.~\eqref{eq: T_eff} to the three different effective entropies
$S_\text{sum}$, 
$S_\text{diff}$, and $S_\text{R}$, we have
\begin{equation}\label{eq: T_sum}
    T_\text{sum} = \frac{\partial_z M|_{z = \zH}}{
        \partial_\zH S_\text{H} 
        + \partial_\zc S_\text{c} \diff \zc \zH
    } 
    = - \frac 1 {2\pi R_3} \left[
        \frac{\zH}{3\zH^2 - 1}
        - \frac{3(7\zH^2 + 3)(\zH^2 - 1)\zH^2}{4 (9\zH^4 - 1)} \nu
        + \mathcal O(\nu^2)
    \right],
\end{equation}
\begin{equation}\label{eq: T_diff}
\begin{aligned}
    T_\text{diff} &= -\frac{\partial_z M|_{z = \zH}}{
        \partial_\zH S_\text{H} 
        - \partial_\zc S_\text{c} \diff \zc \zH
    } = - \frac{1}{3\pi R_3 \nu} \left[
        \frac {2(3\zH^2 + 1)}{(15\zH^4 + 6\zH^2 - 1)(\zH^2 - 1)}
        \right.
    \\
    &\qquad\left.
        {} - \frac{
            (2268 \zH^{10} - 1647 \zH^8 - 1644 \zH^6 + 342 \zH^4 + 108 \zH^2 - 23)
            \zH
        }{
            3(15\zH^4 + 6\zH^2 - 1)^2 (\zH^2 - 1) (3\zH^2 - 1)
        }\nu
        + \mathcal O(\nu^2)
    \right],
\end{aligned}
\end{equation}
{\small
\begin{equation}\label{eq: T_R}
\begin{aligned}
    T_\text R &=  
    \frac{\partial_z M|_{z = \zH}}{
        \frac{\partial_\zH S_\text H} {1 + \lambda S_\text H}
        + \frac{\partial_\zc S_\text c}{1 + \lambda S_\text c} \diff \zc \zH
    } 
    = - \frac{1}{2\pi R_3} \left[
        \frac{(\bar\lambda \zH + 3\zH^2 - 1)\zH}{2\pi (3\zH^2 - 1)^2}\right.
    \\
    &\qquad \left.
        - \frac{(189 \zH^8 + 54 \bar \lambda \zH^7 - 234 \zH^6- 30\bar \lambda \zH^5 + 12 \zH^4 - 2\bar \lambda \zH^3 + 42\zH^2 + 10 \bar \lambda \zH - 9) \zH^2}{4(3\zH^2 + 1)(3\zH^2 - 1)^2}
        \nu + \mathcal O(\nu^2)
    \right],
\end{aligned}
\end{equation}}
where $\bar \lambda$ is a shorthand form of $\pi \lambda R_3 / \mathcal G_3$. The full calculation of the various effective entropies and effective temperatures
can be found in Appendix~\ref{appendix: effective}.

As depicted in the $S$--$T$ diagram in Fig.~\ref{fig: T-eff},
all three of the effective temperatures are negative,
which is not expected for a physical thermodynamic system. Instead, the negative effective temperature should be regarded as an apparent mathematical artifact arising from mapping the nonequilibrium two-horizon system onto an effective equilibrium system. One possible way to remedy this is to introduce a gravitational pressure $P$ as in the extended phase space thermodynamics%
~\cite{Kubiznak:2016qmn,liThermodynamicPropertiesBlack2017}
\begin{equation}
    P = - \frac{\varLambda_3}{8\pi \mathcal G_3} 
    = - \frac{1}{8\pi \mathcal G_3 R_3^2},
\end{equation}
and consider the mass $M$ as the enthalpy of the system, such that
\begin{equation}
    \dif M = T_\text{eff} \dif S_\text{eff} + V_\text{eff} \dif P,
\end{equation}
where the effective volume $V_\text{eff}$ can be calculated by differentiating
the mass with respect to the pressure:
\begin{equation}
    V_\text{eff} = \left(
        \pdiff M P
    \right)_z
    = \frac{\partial_\nu M \partial_{R_3} \nu}{\partial_{R_3} P}
    = - 4\pi\nu \frac{
        (4\nu z^3 + 3z^2 - 1) (z^2 - 1) z^3
    }{
        2 \nu z^3 + 3z^2 - 1
    }.
\end{equation}
When the internal energy $\dif U_\text{eff} = T_\text{eff} \dif S_\text{eff}$ 
decreases as the entropy increases, if $R_3$ is treated as a variable and
increases, the contribution from the $V_\text{eff} \dif P$ term can be positive
and large enough to cancel out the negativity of the effective temperature.

We then investigate the thermodynamic topology of the effective
thermodynamic system by calculating the topological number of the defect given by the extrema of the effective generalised free energy
\begin{equation}
    \frac{\partial\mathcal F_\text{eff}}{\partial \zH} = \pdiff M {\zH} - \frac 1 \tau \left(
        \pdiff {S_\text{eff}} {\zH} + \pdiff {S_\text{eff}} {\zc} \diff \zc\zH 
    \right),
\end{equation}
and with the effective temperature defined as above, we have the defect at
$\tau^{-1} = T_\text{eff}$. 

\begin{figure}
    \centering
    \subcaptionbox{
        The topological number in the parameter space ($\nu$, $\zH$) for the effective thermodynamic system with $S_\text{diff}$, 
        where the majority of the parameter space gives the topological number of $+1$, but when $\zH$ is close to the Nariai limit $\zN$,
        the topological number can be $-1$ or $0$.\label{fig: S_diff-defect}
    }{
        \includegraphics[width=0.48\textwidth]{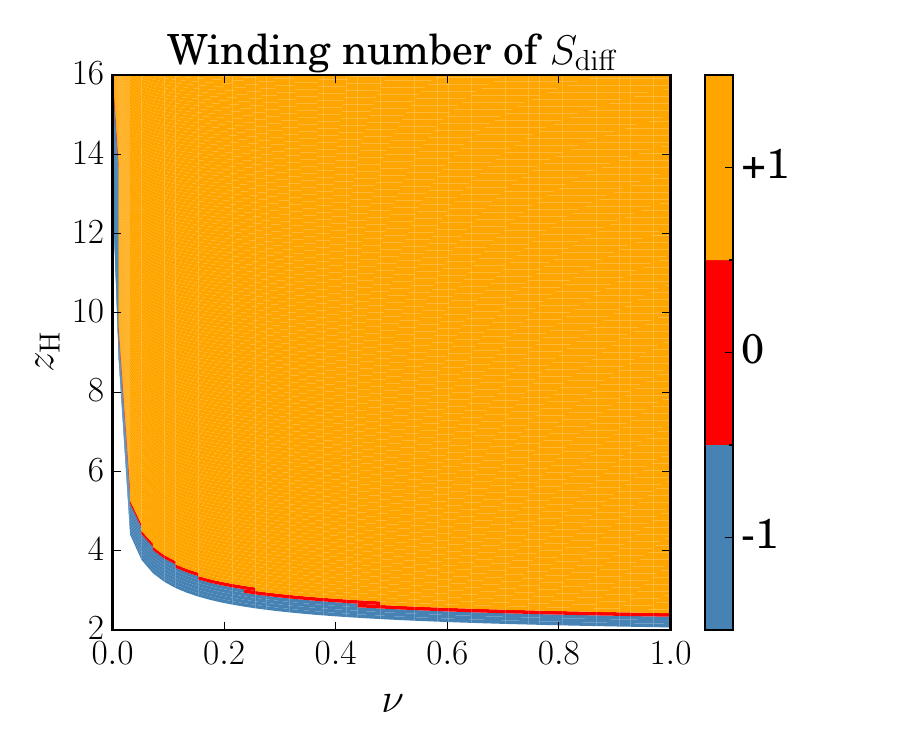}
    }%
    \hfill{}%
    \subcaptionbox{
        The positivity of the heat capacity in the parameter space ($\nu$, $\zH$) for the effective thermodynamic system with $S_\text{diff}$.%
        \label{fig: C_diff}
    }{
        \includegraphics[width=0.48\textwidth]{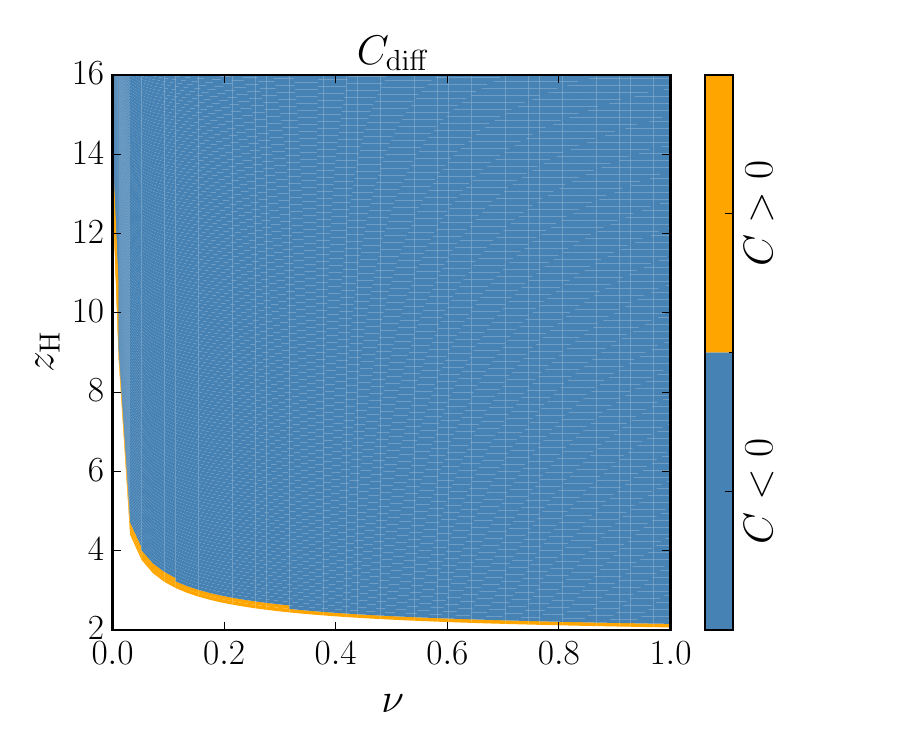}
    }
    \caption{
        Comparison of the topological number and the heat capacity for the effective thermodynamic system with $S_\text{diff}$.
        In the plot, $R_3 = \mathcal G_3 = 1$.
    }
\end{figure}

Numerically scanning through the parameter space
($\nu \in [0.01, 1]$, $\zH \in (\zN, 1000]$, $\lambda \in (0, 1)$, 
setting the unit $R_3 = \mathcal G_3 = 1$), 
we find that the topological numbers of $(S_\text{sum}, T_\text{sum})$, 
$(S_\text{R}, T_\text{R})$ are always $W=+1$. 
However, when $\zH$ is close to the Nariai limit $\zN$,
the topological number of $(S_\text{diff}, T_\text{diff})$ can be $W=-1$ or $W=0$,
as depicted in Fig.~\ref{fig: S_diff-defect}.
\begin{figure}
    \centering
    \includegraphics[width=0.6\textwidth]{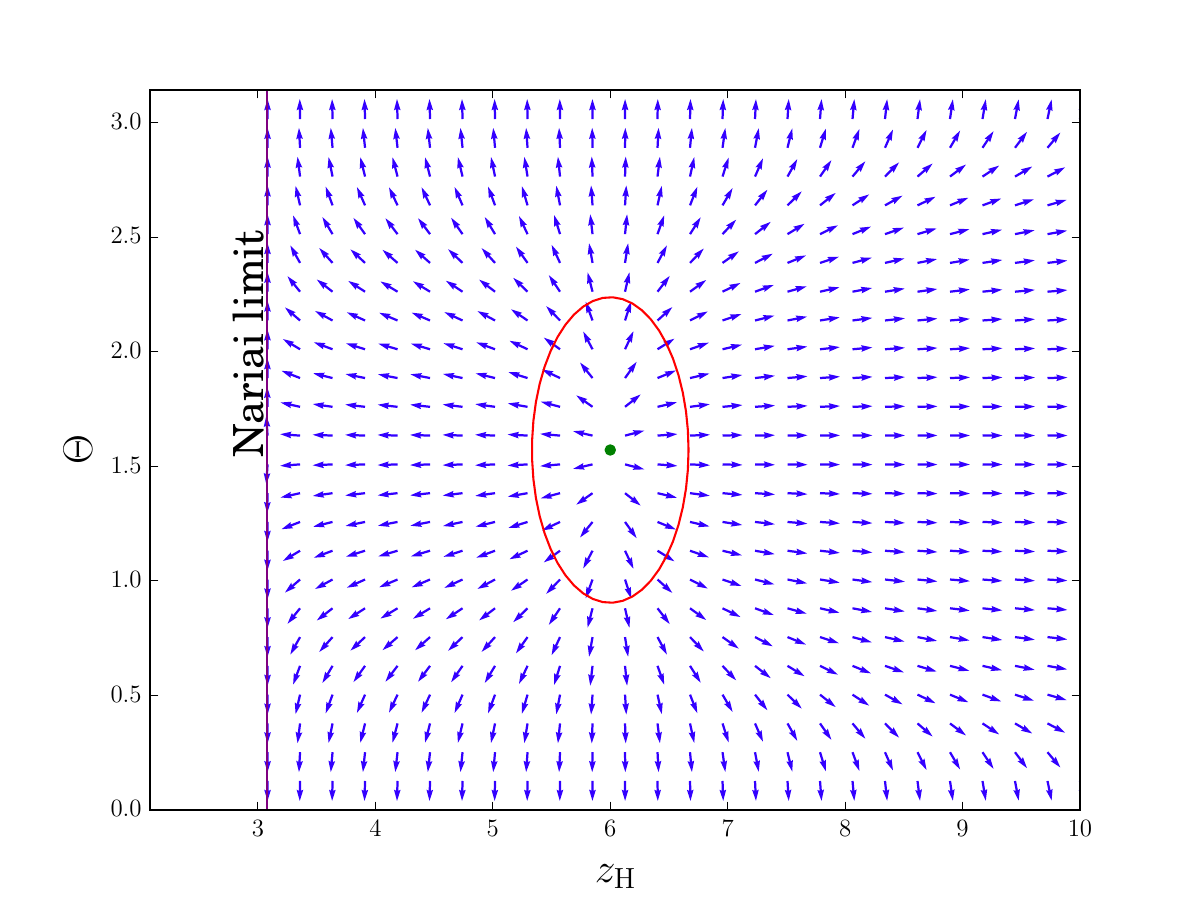}
    \caption{
        The distribution of the $\vec{n}_\text{R}$ vector field in the 
        $(z, \varTheta)$ plane, $\nu = 0.1$, $\lambda = 0.1$,
        where the defect and its corresponding contour $C^+$ are also shown.%
        \label{fig: S_R-defect}
    }
\end{figure}

The heat capacity is calculated by:
\begin{equation}\label{eq: C_eff}
    C_\text{eff} = 
        \pdiff {M} {T_\text{eff}}
    = \frac{\partial_z M|_{z = \zH}}{
        \partial_\zH T_\text{eff}
        + \partial_\zc T_\text{eff} \diff  \zc\zH
    }.
\end{equation}

Examining the positivity of the heat capacity, it is equivalent to examining the positivity of the denominator of Eq.~\eqref{eq: C_eff}. 
The numerical result of the positivity is shown in Fig.~\ref{fig: C_diff}.
We find that the positivity of the heat capacity disagrees with the topological number:
as the topological number is $W=+1$, the heat capacity is negative, and as the topological number is $W=-1$, the heat capacity is positive. 
This disagreement is due to the negative effective temperature $T_\text{eff}$,
as the relation between the second derivative of the free energy and the heat capacity is
\begin{equation}\label{eq: F and C}
    \pdiff[2] {\mathcal F_\text{eff}} {S_\text{eff}} = \frac{T_\text{eff}}{C_\text{eff}}.
\end{equation}

On the other hand, at the defect,
\begin{equation}\label{eq: F and W}
    \pdiff[2]{\mathcal F_\text{eff}}{z}
    =
    \pdiff[2]{\mathcal F_\text{eff}}{S_\text{eff}}
    \left(\diff{S_\text{eff}}{z}\right)^2 
    + \left(\pdiff{S_\text{eff}} z\right)^2 \left(
        T_\text{eff} - \frac 1 \tau
    \right)
    = \pdiff[2]{\mathcal F_\text{eff}}{S_\text{eff}}
    \left(\diff{S_\text{eff}}z\right)^2,
\end{equation}
whose sign determines the topological number.
Hence, when $T_\text{eff} < 0$, there is a sign difference between the topological number and the heat capacity. Note that the thermodynamic stability requires that the free energy reaches a local minimum, namely, a positive second derivative of the free energy indicates a stability, which is agreed by the topological number~\eqref{eq: F and W} but not by the heat capacity when the effective temperature is negative. We hence favour the criteria provided by the topological numbers over the heat capacities.

\begin{figure}
    \centering
    \subcaptionbox{
        The distribution of the $\vec{n}_\text{diff}$ vector field in the $(z, \varTheta)$ plane, $\nu = 0.1$, where the two defects and their corresponding contours $C^+$ are also shown.%
        \label{fig: S_diff-2-defects}
    }{
        \includegraphics[width=0.525\textwidth]{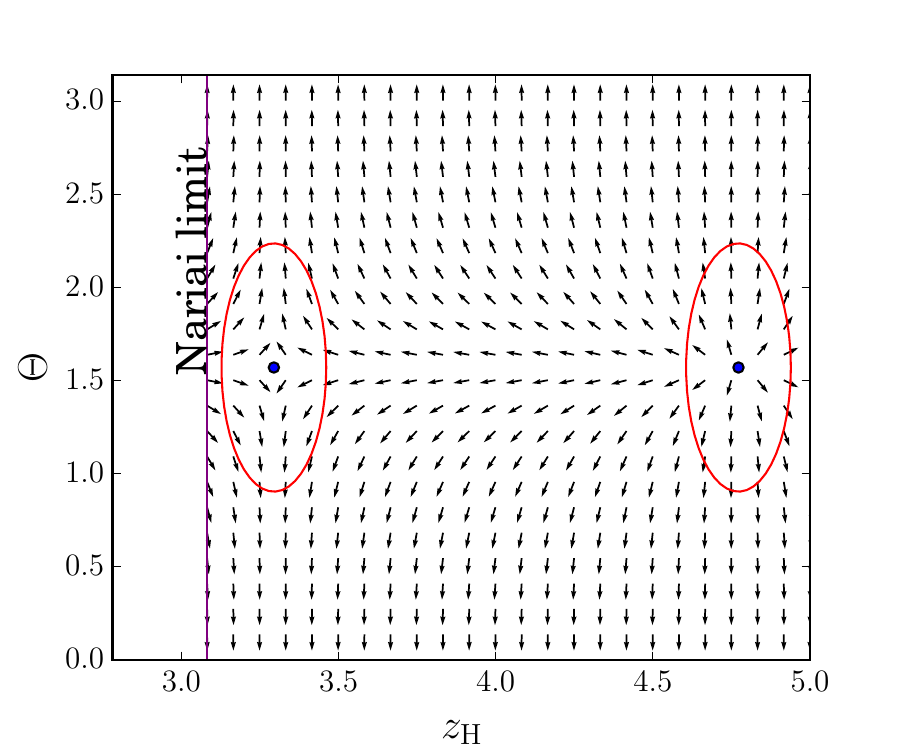}
    }%
    \hfill{}%
    \subcaptionbox{
        The distribution of the $\vec{n}_\text{diff}$ vector field
        with two defects merged.
        $\nu = 0.082\,55$, $\tau = - 217.1$.%
        \label{fig: S_diff-merged}
    }{
        \includegraphics[width=0.435\textwidth]{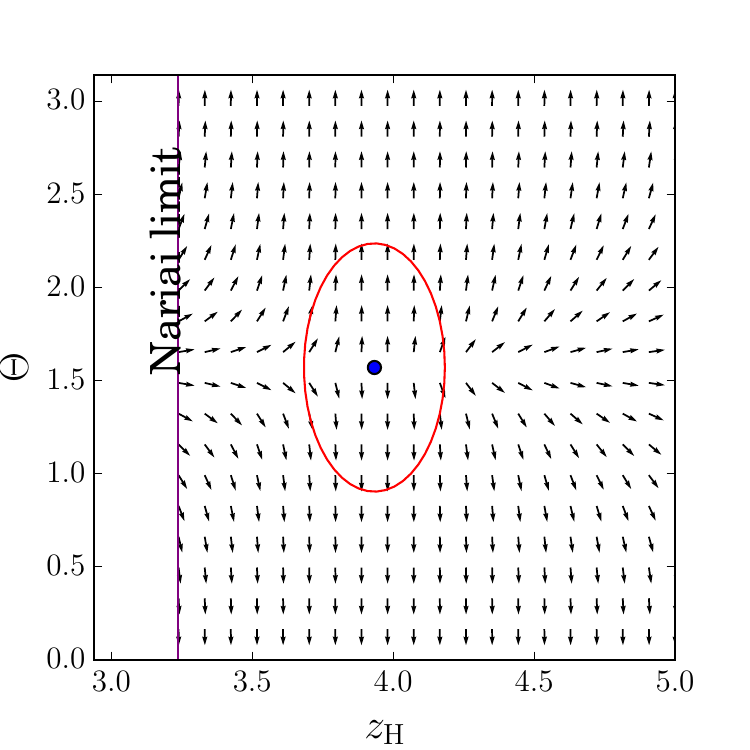}
    }%
    \caption{
        The distribution of $\vec n_\text{diff}$. 
        In the plot, $R_3 = \mathcal G_3 = 1$.
    }
\end{figure}

As shown in Fig.~\ref{fig: S_diff-2-defects}, the first component of the topological current
$\phi^1 = \partial \mathcal F_\text{diff} / \partial \zH$ has two zeros for 
$1/\tau = T_\text{diff}$ that is negative and larger than the minimal temperature,
which gives two defects with opposite topological numbers, the smaller-$\zH$ one with $W = -1$ and 
the larger-$\zH$ one with $W = +1$, and the total topological number is $0$.
When $1/\tau$ reaches the minimal temperature, the two defects merge into one with $W = 0$, shown in red in Fig.~\ref{fig: S_diff-defect},
and in Fig.~\ref{fig: S_diff-merged}.

The topological numbers of defects of the three effective 
thermodynamic systems
(characterised by the effective entropies $S_\text{sum}$, $S_\text{diff}$ and $S_\text{R}$, respectively)
indicate that, 
if the interaction between the two horizons gives rise to an effective entropy
that is the sum of the two horizons' entropies, 
or the sum of the R\'enyi entropies,
the effective thermodynamic system is globally stable across the entire parameter
space.
If the interaction between the two horizons renders the effective entropy to be
the difference of the two horizons' entropies,
the effective thermodynamic system can be unstable when the two horizons are close
to the Nariai limit.
Due to the negative effective temperature, the topological number and the heat capacity disagree on the sign.

Since the quantum or microscopic nature of black hole thermodynamics is not fully understood, there
is no strong theoretical reason to prefer one effective entropy prescription
over another at the present stage.
However, the qualitative difference between the three prescriptions is physically
suggestive.

This sensitivity of the topological classification to the form of the effective
entropy suggests that thermodynamic topology can serve as a diagnostic
tool to distinguish between different effective entropy prescriptions,
provided that an independent stability criterion becomes available in the future.
If such an analysis reveals an unstable effective thermodynamic phase near the Nariai limit, 
the difference entropy prescription $S_\text{diff}$, or the modification thereof, 
would be favoured;
conversely, a universally stable conclusion would support the sum or R\'enyi
prescriptions.

\section{New massive gravity black hole: classical comparison}%
\label{section: NMG}

\subsection{NMG black hole solution and thermodynamics}
In the quantum dS black hole solution, the quantum backreaction is encoded in the parameter
$\nu = \ell / R_3$.
In the limit $\nu \to 0$ the quantum backreaction vanishes, and the solution reduces to
a classical Schwarzschild dS solution in three dimensions,
which does not have a black hole horizon,
but only a cosmological horizon. Note that the full effective action of the brane theory takes the form~\cite{emparanBlackHolesDS$_3$2022}
\begin{equation}\label{eq: NMG action}
    I_\text{effective} = I_\text{NMG} + \mathcal O(\ell^4) + I_\text{CFT},
    \quad
    I_\text{NMG} = \frac 1 {16\pi G_3} \int \dif[3] x \sqrt{-g} \left[
        R - \frac{2}{R_3^2} - \ell^2\left(
            R_{\mu\nu}R^{\mu\nu} - \frac 38 R^2
        \right)
    \right],
\end{equation}
where $I_\text{NMG}$ is the action of the NMG~\cite{bergshoeffMassiveGravityThree2009},
a non-linear completion of the Pauli--Fierz massive graviton theory,
which constitutes the leading higher-derivative correction to the
Einstein--Hilbert term, $I_\text{CFT}$ denotes the CFT contribution, 
and $\mathcal O(\ell^4)$ represents higher-order curvature terms.

If we truncate the effective action to $I_\text{NMG}$ alone and ignoring contributions from $I_\text{CFT}$, 
the equations of motion admit the following Schwarzschild-dS-like solution~\cite{Kwon:2013ffa},
which serves as a classical counterpart of the quantum dS black hole:
\begin{equation}
    ds^2_\text{NMG} = - f(r) \dif t^2 + \frac{\dif r^2}{f(r)} + r^2 \dif \phi^2,
    \quad
    f(r) =  1 - 8G_3 M - \frac {r^2}{R_3^2} + b \frac{r}{R_3},
\end{equation}
where $b$ is a dimensionless parameter. 
When $\varDelta := b^2 - 32 G_3 M + 4 > 0$, 
the solution admits two horizons located at $r = R_3(b \pm \sqrt{\varDelta})/2$,
where the ``$+$'' root gives the cosmological horizon $\rc$ and the ``$-$'' root gives the black hole horizon $\rH$. The thermodynamic quantities of the NMG dS black hole at each horizon are:
\begin{equation}
    T_\text{H} = T_\text{c} = \frac{\rc - \rH}{4\pi R_3^2},
    \quad
    S_\text{H} = -\frac{\pi (\rc - \rH)}{2 G_3}  = - S_\text{c},
    \quad
    E = \frac{(\rc - \rH)^2}{16 G_3 R_3^2},
\end{equation}
and they satisfy the first law of thermodynamics at each horizon:
\begin{equation}\label{eq: first law (NMG)}
    \dif E = -T_\text{H} \dif S_\text{H} = T_\text{c} \dif S_\text{c},
\end{equation}
which is very similar to the quantum dS black hole except for a sign difference.
The negative entropy of the black hole horizon was also found in other
higher-derivative gravity theories, which may result from a new type of instability~\cite{Cvetic:2001bk,Cai:2009ac}.

However, the heat capacities
\begin{equation}
    C_\text{H} = C_\text{c} =  \diff E {T_\text{H}} 
    = \frac{\pi}{2 G_3} (\rc - \rH) > 0,
\end{equation}
are positive at both horizons, indicating thermodynamic stability of the NMG dS black hole, which is in contrast to the case of the quantum dS black hole.

\subsection{Thermodynamic topology of the NMG dS black hole}

Applying the topological current theory to the NMG dS black hole, 
we can calculate the topological number at each horizon.

\begin{figure}[h]
    \centering
    \includegraphics[width=0.8\textwidth]{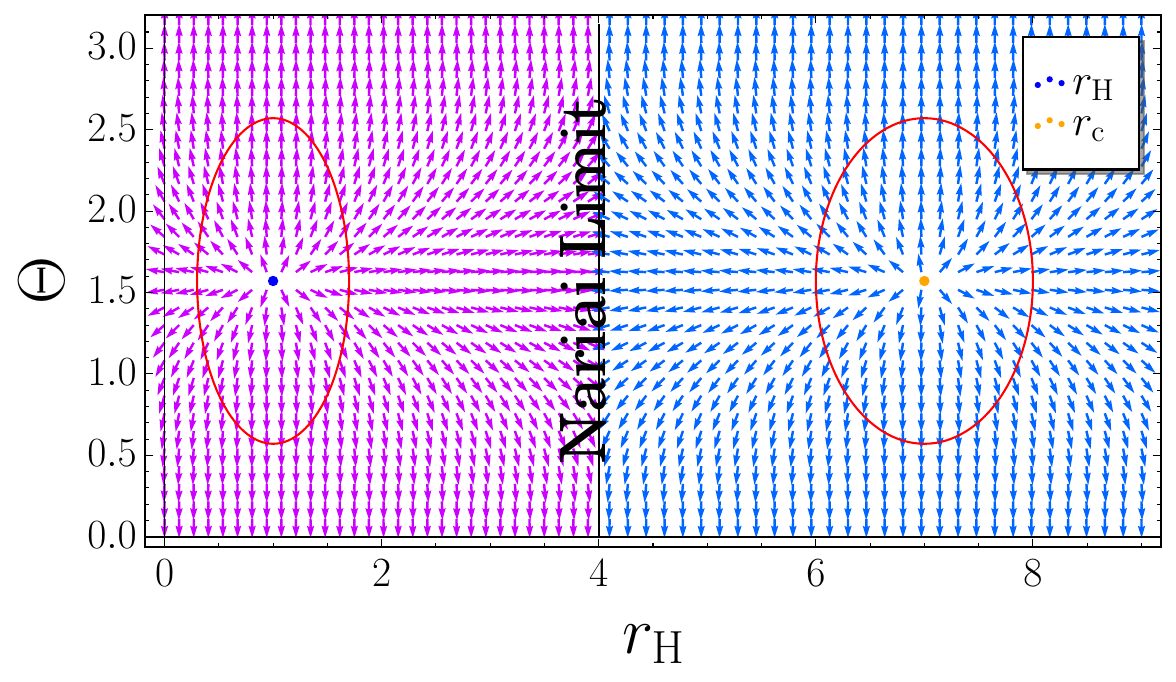}
    \caption{
        The distribution of the $\vec{n}$ vector fields in the $(r, \varTheta)$ plane for the NMG BH.
    }\label{fig: NMG-defect}
\end{figure}

The generalised free energies at the black hole horizon and the cosmological horizon are defined respectively as
\begin{equation}
    \mathcal{F}_\text{H} = E + \frac{S_\text{H}}{\tau_\text{H}},
    \quad
    \mathcal{F}_\text{c} = E - \frac{S_\text{c}}{\tau_\text{c}},
\end{equation}
noting that the signs are opposite to those in the quantum dS black hole case due to the sign difference
in the first law Eq.~\eqref{eq: first law (NMG)}.
The sign difference between the two generalised free energies cancels 
the sign difference in the entropies ($S_\text H = - S_\text c$),
hence we can write
\begin{equation}
    \mathcal F_\text H = \mathcal F_\text c = E - \frac{S}{\tau} 
    = \frac{\rc - \rH}{16 G_3 R_3} \left(
        \frac{\rc - \rH}{R_3} - 8\pi \frac {R_3} \tau
    \right),
\end{equation}
but with the understanding that $\rc$ and $\rH$ are related by $\rc + \rH = b$. 

The topological current is given by
\begin{equation}
    \vec \phi_i(r_i, \varTheta) = \begin{pmatrix}
        \diff{\mathcal F_i} {r_i} \\
        - \cot \varTheta \csc \varTheta
    \end{pmatrix},
    \quad
    W_i(r_0, \varTheta_0)
        = \frac 1 {2\pi}\oint\limits_{C^+(r_0, \varTheta_0)}  \dif \varOmega_i,
\end{equation}
where $i = \text H, \text c$.
Although $\phi_\text H^1 = - \phi_\text c^1$, 
when calculating the topological number,
the difference in $\rH$ and $\rc$ gives an extra minus sign, 
hence the topological numbers at both horizons are the same and equal to $W=+1$,
and depicted in Fig.~\ref{fig: NMG-defect}.

As a classical counterpart to the quantum dS black hole, the NMG dS black hole yields $W = +1$ at both
horizons, in contrast to $W = -1$ for the quantum dS black hole, which
encodes quantum corrections to all orders via the braneworld mechanism, while the classical NMG dS black hole retains only the leading higher-derivative term. The discrepancy indicates that quantum corrections can qualitatively alter the
thermodynamic topology of a gravitational system.
The topological number may therefore serve as an indicator to distinguish 
between classical black holes and ones with quantum effects.

\section{Conclusion}\label{section: conclusion}

In this work, 
we investigated the thermodynamic topology of the three-dimensional quantum
dS black hole, which contains a black hole horizon and a cosmological horizon, as well as quantum corrections from the braneworld mechanism. By applying Duan's $\phi$-mapping topological current theory to each horizon
treated as a separate thermodynamic system,
we showed that the topological number at both horizons are $W = -1$ across the entire parameter space $(\nu, \zH)$, 
indicating thermodynamic instability at both horizons, which is consistent with the negativity of the heat capacities.

We further studied the effective thermodynamic system that incorporates both
horizons as a whole, employing three different prescriptions for the effective
entropy: the simple sum $S_\text{sum}$, the difference $S_\text{diff}$, and the
R\'enyi entropy $S_\text{R}$.
It was shown that all three effective temperatures turn out to be negative,
suggesting that the extended phase space formulation with gravitational pressure
may be necessary to obtain a physically meaningful effective thermodynamic
description.

For the topological classification, 
the sum and R\'enyi entropy prescriptions always yield $W = +1$, 
in contrast to the single-horizon analysis.
However, the difference entropy prescription $S_\text{diff}$ exhibits richer
topological structure:
when $\zH$ is close to the Nariai limit $\zN$, 
the topological number can become $-1$ or $0$, owing to the emergence of two
defects with opposite topological charges that merge at the minimal effective
temperature.
Due to the negative effective temperature, 
the topological number and the heat capacity disagree.
We argued that if the stability analysis is based on the second derivative of the free energy, one can adopt the criterion given by the topological number.

To see the effect of quantum corrections on thermodynamic topology, we take the classical dS black hole from NMG as a classical counterpart under the same topological framework. We showed that
the NMG dS black hole, whose two-horizon structure arises from the leading higher-derivative
correction to the brane effective action, yields $W = +1$ at both horizons,
in agreement with the positivity of its heat capacities. While for 
the quantum dS black hole, both horizons
carry $W = -1$ when two horizon are treated as separate thermodynamic system.
Since the three-dimensional quantum dS black hole encodes quantum corrections to all orders via the braneworld mechanism, whereas the NMG dS black hole retains only the leading term, the difference
indicates that quantum corrections can qualitatively alter the thermodynamic
topological class of a gravitational system, and that the topological number
may serve as an indicator between classical gravity and gravity with quantum effects.

\section*{Acknowledgement}
This work was supported by the National Natural Science Foundation of China (No.~12475069) and Guangdong Basic and Applied Basic Research Foundation (No.~2025A1515011321).

\appendix
\section{Calculation of effective thermodynamic quantities}%
\label{appendix: effective}

By definition, for the quantum dS black hole, the effective entropies are given by
\begin{equation}
\begin{aligned}
    S_\text{sum} &= \frac{\pi R_3}{\mathcal G_3} \left(
        \frac{\zH}{3\zH^2 - 1 + 2\nu \zH^3} 
        + \frac{\zc}{3\zc^2 - 1 + 2\nu \zc^3}
    \right),\\
    S_\text{diff} &= \frac{\pi R_3}{\mathcal G_3} \left(
        \frac{\zc}{3\zc^2 - 1 + 2\nu \zc^3} 
        - \frac{\zH}{3\zH^2 - 1 + 2\nu \zH^3}
    \right),\\
    S_\text R &= \frac 1 \lambda \ln \left[
        \left(
            1 + \frac{\lambda \pi R_3}{\mathcal G_3} \frac{\zH}{3\zH^2 - 1 + 2\nu \zH^3}
        \right)
        \left(
            1 + \frac{\lambda \pi R_3}{\mathcal G_3} \frac{\zc}{3\zc^2 - 1 + 2\nu \zc^3}
        \right)
    \right],
\end{aligned}
\end{equation}
and hence by Eq.~\eqref{eq: T_sum}--\eqref{eq: T_R}:
{\small
\begin{equation}
\begin{aligned}
    T_\text{sum} &= - \frac{\mathcal G_3}{\pi R_3} 
    \left.\pdiff M z\right|_{z = \zH} \left[
        \frac{4 \nu \zH^3 + 3 \zH^2 + 1}{(2 \nu \zH^3 + 3 \zH^2 - 1)^2}
        + \frac{(\nu \zH^3 - 3 \nu \zH - 2)(\nu \zc + 1)^2 \zc^3}
            {(\nu \zc^3 - 3 \nu \zc - 2)(\nu \zH + 1)^2 \zH^3}
        \frac{4 \nu \zc^3 + 3 \zc^2 + 1}{(2 \nu \zc^3 + 3 \zc^2 - 1)^2}
    \right]^{-1},\\
    T_\text{diff} &= \frac{\mathcal G_3}{\pi R_3} 
    \left.\pdiff M z\right|_{z = \zH} \left[
        \frac{4 \nu \zH^3 + 3 \zH^2 + 1}{(2 \nu \zH^3 + 3 \zH^2 - 1)^2}
        - \frac{(\nu \zH^3 - 3 \nu \zH - 2)(\nu \zc + 1)^2 \zc^3}
            {(\nu \zc^3 - 3 \nu \zc - 2)(\nu \zH + 1)^2 \zH^3}
        \frac{4 \nu \zc^3 + 3 \zc^2 + 1}{(2 \nu \zc^3 + 3 \zc^2 - 1)^2}
    \right]^{-1},\\
    T_\text R &= - \frac{\mathcal G_3}{\pi R_3}
    \left.\pdiff M z\right|_{z = \zH} \left[
    \frac{
        4 \nu \zH^3 + 3 \zH^2 + 1
    }{
        (2\nu \zH^3 + 3\zH^2 + \pi \lambda R_3 \zH/\mathcal G_3- 1)
        (2\nu \zH^3 + 3\zH^2 - 1)
    }\right.
    \\
    &\phantom{= {}}
    \left.
    \frac{
        4 \nu \zc^3 + 3 \zc^2 + 1
    }{
        (2\nu \zc^3 + 3\zc^2 + \pi \lambda R_3 \zc/\mathcal G_3- 1)
        (2\nu \zc^3 + 3\zc^2 - 1)
    }
    \frac{
        (\nu \zH^3 - 3 \nu \zH - 2)(\nu \zc + 1)^2 \zc^3
    }{
        (\nu \zc^3 - 3 \nu \zc - 2)(\nu \zH + 1)^2 \zH^3
    }
    \right]^{-1},
\end{aligned}
\end{equation}
}
where
\begin{equation}
    \pdiff M z 
    = \frac{(4\nu z^3 + 3z^2 + 1)(z^2 - 1)}
        {8 \mathcal G_3(2\nu z^3 + 3z^2 - 1)^3}.
\end{equation}

To cancel $\zc$ and get the dependence of $S_\text{eff}$s and $T_\text{eff}$ on $\zH$, one must solve the relation Eq.~\eqref{eq: x_1}, 
which can be done numerically, 
or via a perturbative expansion in $\nu$
by inserting the ansatz $\zc = \zH + \nu z_1 + \cdots$ into Eq.~\eqref{eq: x_1}, 
and expanding the equation order by order in $\nu$:
\begin{equation}
    \zc = \zH - \frac 1 2 (\zH^2 - 1) \zH^2 \nu
        + \frac 1 8 (3\zH^2 - 1) (\zH^2 - 1) \zH^3 \nu^2 
        + \cdots.
\end{equation}

\end{document}